\documentclass[
    aps,
    prl,
    reprint,
    superscriptaddress,
    amsmath,
    amssymb,
    floatfix
]{revtex4-2}

\usepackage{mathtools}
\usepackage{slashed}
\usepackage{bm}

\usepackage{graphicx}
\graphicspath{{pictures/}}

\usepackage{multirow}
\usepackage{array}

\usepackage{xcolor}
\usepackage{hyperref}

\newcommand{\prlsection}[1]{%
    \par\indent\textit{#1.---}\enspace\ignorespaces
}

\begin{document}

\title{Three-loop electroweak threshold corrections
to the top-quark Yukawa coupling and mass}

\author{M.~A.~Bezuglov}
\affiliation{II.~Institut f\"ur Theoretische Physik,
Universit\"at Hamburg, Hamburg, Germany}

\author{B.~A.~Kniehl}
\affiliation{II.~Institut f\"ur Theoretische Physik,
Universit\"at Hamburg, Hamburg, Germany}

\author{O.~L.~Veretin}
\affiliation{Institut f\"ur Theoretische Physik,
Universit\"at Regensburg, Regensburg, Germany}

\begin{abstract}

The precise determination of the top-quark Yukawa coupling is essential for studies of the stability of the electroweak vacuum and the evolution of the Standard Model parameters to high energy scales. We calculate the three-loop mixed QCD-electroweak and electroweak corrections of orders $\mathcal{O}(\alpha\alpha_s^2)$, $\mathcal{O}(\alpha^2\alpha_s)$, and $\mathcal{O}(\alpha^3)$ to the relationship between the pole and $\overline{\mathrm{MS}}$ masses of the top quark in the gaugeless limit of the Standard Model. The master integrals are evaluated numerically using our implementation of the Frobenius method. We also calculate the three-loop corrections to the relation between the Fermi constant and the Higgs vacuum expectation value, independently confirming the results of a previous study. Combining both calculations, we obtain the three-loop threshold corrections to the top-quark Yukawa coupling. At the matching scale $\mu=M_t$, the individual electroweak and mixed three-loop contributions to the Yukawa matching coefficient are one to two orders of magnitude smaller than those to the mass ratio. Nevertheless, the contribution of order $\mathcal{O}(\alpha^2\alpha_s)$ exceeds that of order $\mathcal{O}(\alpha\alpha_s^2)$ in magnitude by a factor of about $4.6$, demonstrating the numerical importance of corrections involving higher powers of the electroweak coupling.
\end{abstract}


\maketitle

The top quark has the largest Yukawa coupling among the fermions of the Standard Model (SM) and plays a special role in the physics of the Higgs sector. In particular, the stability of the electroweak vacuum depends strongly on the balance between the top-quark Yukawa coupling and the Higgs self-coupling. Extrapolating the SM to high energy scales, the present knowledge of its parameters places the electroweak vacuum close to the boundary between stability and metastability~\cite{Bezrukov:2012sa,Bednyakov:2015sca,Hiller:2024zjp}. Thus, the precise determination of these parameters at the electroweak scale is essential for understanding the behavior of the SM at energies far beyond those directly accessible in experiments.

The interpretation of increasingly precise measurements of the top-quark mass in terms of the parameters of the SM Lagrangian remains a theoretical challenge~\cite{CMS:2024irj, ATLAS:2024kxj, ATLAS:2024dxp}. Further improvements in precision are expected at future electron-positron colliders~\cite{Altmann:2025feg,FCC:2025lpp}. In particular, studies of top-quark pair production near threshold at the proposed FCC-ee indicate that an experimental precision of order $10$~MeV in the determination of the top-quark mass in a short-distance scheme may be achievable~\cite{Defranchis:2025auz}. 
The intrinsic renormalon ambiguity of the quark pole
mass~\cite{Beneke:2016cbu} necessitates the use of
short-distance mass definitions in high-precision
measurements. Accurate perturbative relations between
different mass schemes and the running SM parameters
are therefore essential for exploiting the precision
of future experiments.

The determination of the SM parameters at high energy scales requires both the threshold corrections relating the physical input quantities to the parameters defined in the modified minimal-subtraction ($\overline{\mathrm{MS}}$) scheme and the renormalization group (RG) functions governing their subsequent evolution. While the RG functions for the Yukawa and Higgs self-couplings are known through three loops~\cite{Chetyrkin:2012rz,Bednyakov:2012en,Bednyakov:2013eba}, the corresponding three-loop electroweak threshold corrections remain incomplete. The pure quantum chromodynamics (QCD) corrections to the relation between the pole and $\overline{\mathrm{MS}}$ quark masses are known through four loops~\cite{Tarrach:1980up,Gray:1990yh,Chetyrkin:1999ys,Chetyrkin:1999qi,Melnikov:2000qh,Marquard:2015qpa,Marquard:2016dcn}, and the electroweak and mixed QCD-electroweak threshold corrections have been calculated through two loops~\cite{Hempfling:1994ar,Jegerlehner:2003py,Eiras:2005yt,Kniehl:2014yia,Kniehl:2015nwa}. Recently, the three-loop mixed QCD-QED corrections to the quark mass relation~\cite{Chen:2026jid} and the $\mathcal{O}(\alpha\alpha_s^2)$ corrections to the top-quark mass in the full SM~\cite{Gaggero:2026vmh} were obtained.

The numerical importance of the electroweak corrections to the quark mass relation does not directly reflect their importance for the matching of the Yukawa coupling. In a renormalization prescription that ensures the gauge independence of the $\overline{\mathrm{MS}}$ masses, Higgs-boson tadpole contributions can be numerically large~\cite{Jegerlehner:2012kn,Kniehl:2014yia,Kniehl:2015nwa}. At lower orders, these contributions largely cancel upon combining the mass relation with the electroweak parameter $\Delta\bar{r}$ ~\cite{Sirlin:1980nh}, which relates the Fermi constant to the Higgs vacuum expectation value. An alternative approach based on a tadpole-free definition of the vacuum expectation value~\cite{Martin:2016xsp} is implemented in the SMDR package~\cite{Martin:2019lqd}. Within this framework, the three-loop corrections to the Fermi constant in the gaugeless limit have recently been calculated~\cite{Martin:2025cas}. This provides an independent reference for our calculation.

In this Letter, we calculate the three-loop corrections of orders
$\mathcal{O}(\alpha\alpha_s^2)$, $\mathcal{O}(\alpha^2\alpha_s)$,
and $\mathcal{O}(\alpha^3)$ to the top-quark mass relation
in the gaugeless limit of the SM.
Combining these results with our independent three-loop
calculation of $\Delta\bar{r}$, which confirms the result
of Ref.~\cite{Martin:2025cas} after accounting for the difference
in renormalization prescriptions, we obtain the corresponding
threshold corrections to the top-quark Yukawa coupling.
We find that the numerical hierarchy of the three-loop
electroweak and mixed QCD-electroweak corrections differs
substantially between the mass relation and the Yukawa
matching coefficient.

\prlsection{Calculation}
We work in the gaugeless limit of the SM, defined by $g,g'\to 0$, where $g$ and $g'$ are the $SU(2)_L$ and $U(1)_Y$ gauge couplings, respectively, while keeping the vacuum expectation value, top-quark Yukawa coupling, Higgs self-coupling, and strong coupling fixed. In this limit, the electroweak gauge bosons decouple, while the interactions involving the Higgs and Goldstone bosons are retained.

Following Ref.~\cite{Kniehl:2014yia}, we determine the complex pole $\mathcal{M}_t$ of the top-quark propagator perturbatively through three loops, neglecting flavor mixing and including Higgs-boson tadpole contributions to ensure the gauge independence of the mass counterterms. Expressing the bare parameters in terms of the renormalized ones and taking the real part of the complex pole, $M_t=\operatorname{Re}\mathcal{M}_t$, we obtain the finite relation between $M_t$ and the $\overline{\mathrm{MS}}$ mass $m_t(\mu)$, where $\mu$ is the renormalization scale.

The $\overline{\mathrm{MS}}$ Yukawa coupling
$y_t(\mu)=\sqrt{2}m_t(\mu)/v(\mu)$ can be expressed
in terms of the Fermi constant $G_F$ using the relation
$
    \sqrt{2}G_F=
    (1+\Delta\bar{r}(\mu))/v^2(\mu),
$
where $v(\mu)$ is the $\overline{\mathrm{MS}}$ vacuum
expectation value. In the gaugeless limit, only the
$W$-boson self-energy at zero external momentum
contributes to $\Delta\bar{r}(\mu)$~\cite{Martin:2025cas}.

Following Ref.~\cite{Kniehl:2014yia}, we introduce the
Yukawa mass
$m_{Y,t}(\mu)=2^{-3/4}G_F^{-1/2}y_t(\mu)$.
Eliminating $v(\mu)$, we obtain
\begin{equation}
    m_{Y,t}(\mu)=M_t[1+\delta_t(\mu)]
    =\frac{m_t(\mu)}{\sqrt{1+\Delta\bar{r}(\mu)}},
    \label{eq:yukawa_mass}
\end{equation}
where $\delta_t(\mu)$ is the threshold correction
to the top-quark Yukawa coupling. In the absence
of electroweak corrections, the two running masses coincide. Their difference thus reflects the different structure of the electroweak corrections to the mass relation and the Yukawa matching coefficient.
\begin{figure}[t]
    \centering
    \includegraphics[width=\columnwidth]{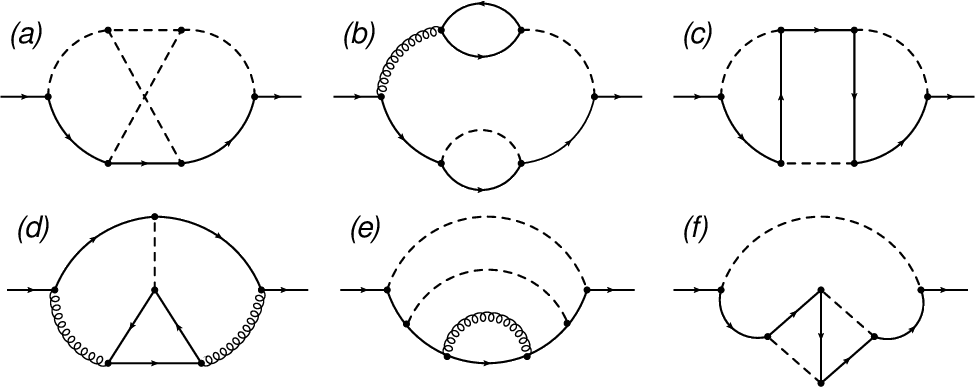}
    \caption{Representative three-loop
    diagrams contributing to the top-quark self-energy
    in the gaugeless limit of the SM. Solid, dashed,
    and curly lines represent quarks, scalar bosons,
    and gluons, respectively.}
    \label{fig:tpoleDiagrams}
\end{figure}

The Feynman diagrams are generated using QGRAF~\cite{Nogueira:1991ex} and DIANA~\cite{Tentyukov:1999is}. In the gaugeless limit of the SM, we obtain approximately $8000$ diagrams contributing to the top-quark self-energy. Higgs-boson tadpole contributions are included following Refs.~\cite{Kniehl:2014yia,Kniehl:2015nwa}.

Using our own tensor-reduction code written in FORM~\cite{Kuipers:2012kq}, we obtain approximately $200\,000$ scalar Feynman integrals, which, upon partial fraction decomposition, can be mapped onto three topologies.

We use an anticommuting Dirac matrix $\gamma_5$. This is justified by noting that the only potential complication is the internal fermion loop with a pseudoscalar???gluon???gluon structure (an example is shown in Fig.~\ref{fig:tpoleDiagrams}(d)); however, this subgraph is finite, so the choice of $\gamma_5$ prescription does not affect the renormalized result.

For the integration-by-parts (IBP) reduction~\cite{Tkachov:1981wb,Chetyrkin:1981qh}, we combine LiteRed~\cite{Lee:2012cn,Lee:2013mka} and Kira~\cite{Maierhofer:2017gsa,Klappert:2020nbg} with our own code. We reduce the initial set of approximately $200\,000$ scalar integrals to a minimal basis of approximately $800$ master integrals (MIs).

The MIs are evaluated numerically using the method of differential equations~\cite{Kotikov:1990kg,Remiddi:1997ny,Gehrmann:1999as}. Introducing the dimensionless variable $x=M_t^2/M_H^2$, we derive systems of differential equations of the form
\begin{equation}
    \frac{d}{dx}\mathbf{I}(x,\varepsilon)
    =
    A(x,\varepsilon)\mathbf{I}(x,\varepsilon),
    \label{eq:mi_differential_system}
\end{equation}
where $\mathbf{I}(x,\varepsilon)$ is a vector of MIs and $A(x,\varepsilon)$ is a matrix of rational functions of $x$ and $\varepsilon=(4-d)/2$. The boundary conditions at $x=0$ are obtained using our own implementation of the large-mass expansion~\cite{Pak:2010pt}, which reduces the boundary integrals to three-loop vacuum integrals, single-scale on-shell integrals, and products of lower-loop integrals. We then analytically continue the solutions to the physical point $x=M_t^2/M_H^2$.

The choice of the MI basis is particularly important for the numerical solution of the differential equations. The IBP reduction coefficients may contain so-called bad denominators~\cite{Smirnov:2020quc}. Denominator factors depending simultaneously on $x$ and $\varepsilon$ may introduce spurious singular points whose positions depend on $\varepsilon$, complicating analytic continuation by local series expansions.

Although a systematic procedure for improving the MI basis is available~\cite{Smirnov:2020quc}, a simpler heuristic approach proves sufficient for our calculation. We give preference to MIs in which only massive propagators are raised to powers greater than one and ensure that the basis is minimal. These two considerations allow us to eliminate the unwanted denominator factors and substantially reduce the size of the matrix elements of the differential systems.

Using the Libra package~\cite{Lee:2020zfb}, we bring the differential systems into Fuchsian form and remove resonances between eigenvalues of the residue matrices that differ by nonzero integers by means of balance transformations~\cite{Lee:2014ioa,Lee:2017oca}. This simplifies the construction of local series solutions by the Frobenius method~\cite{Lee:2017qql}.

We use our implementation of the Frobenius method and analytic continuation, originally developed for the high-precision evaluation of Lauricella functions~\cite{Bezuglov:2025xol,Bezuglov:2025msm}, and adapt it to large systems of differential equations, typically comprising $200$--$300$ MIs.

In the vicinity of a regular singular point $x_0$, the fundamental solution matrix $U$ of Eq.~\eqref{eq:mi_differential_system} can be represented in the form
\begin{equation}
    U(x,\varepsilon)=
    \sum_{\lambda\in S}
    z^\lambda
    \sum_{n=0}^{\infty}
    \sum_{k=0}^{m_\lambda}
    C_{n,k}^{(\lambda)}(\varepsilon)
    z^n\ln^k z,
    \label{eq:frobenius_solution}
\end{equation}
where $z=x-x_0$, $S$ is a set of representatives of the eigenvalues of the residue matrix modulo integer differences, and $m_\lambda$ determines the maximal logarithmic power. Each representative is chosen such that the other eigenvalues in its group differ from it by nonnegative integers. The coefficient matrices $C_{n,k}^{(\lambda)}$ are determined from recurrence relations obtained by substituting Eq.~\eqref{eq:frobenius_solution} into the differential equation. Multiplying $U$ by a vector of integration constants yields the solution satisfying the prescribed boundary conditions. Analytic continuation is performed by matching local series solutions in overlapping regions of convergence along a path passing above the singular points on the real axis in the complex $x$ plane. The resulting imaginary parts agree with those obtained independently using the sector-decomposition method ~\cite{Binoth:2000ps,Binoth:2003ak}.

Instead of expanding the differential equations in $\varepsilon$, we solve them independently at numerical values
$
    \varepsilon\in
    \{\pm jh\mid j=1,\ldots,N\},
    \label{eq:epsilon_grid}
$
where $h$ is the interpolation step. The Laurent coefficients are reconstructed using Lagrange interpolation polynomials after factoring out the pole in $\varepsilon$. The independence of the calculations at individual interpolation points makes this procedure well suited to parallel computation.

Compared with the systems for Lauricella functions, the present differential systems involve higher powers of $\varepsilon$ in both the numerators and denominators of their matrix elements. This may lead to numerical instabilities in the reconstruction of the Laurent coefficients. We overcome these difficulties by increasing $h$ and $N$ and, where necessary, retaining more terms in the Frobenius series. The numerical accuracy is controlled by varying the interpolation parameters and the truncation of the local series, as described in Refs.~\cite{Bezuglov:2025xol,Bezuglov:2025msm}.

The Laurent coefficients of the MIs are evaluated with an estimated absolute accuracy of $10^{-40}$ through $\mathcal{O}(\varepsilon^3)$, with a small subset of integrals requiring terms through $\mathcal{O}(\varepsilon^4)$. As independent checks, we compare selected MIs with the results obtained using the sector-decomposition method~\cite{Binoth:2000ps,Binoth:2003ak}, as implemented
in FIESTA~\cite{Smirnov:2008py, Smirnov:2015mct, Smirnov:2021rhf} and
pySecDec~\cite{Borowka:2017idc,Borowka:2018goh, Heinrich:2021dbf, Heinrich:2023til},
as well as with the results obtained using
AMFlow~\cite{Liu:2022chg}.

The calculation of $\Delta\bar{r}$ proceeds along similar lines but involves only vacuum integrals, since the required contributions in the gaugeless limit are obtained from the $W$-boson self-energy at zero external momentum~\cite{Martin:2025cas}. Approximately $8000$ diagrams give rise to approximately $15\,000$ scalar integrals, which are reduced using LiteRed alone to a basis of approximately $60$ MIs. In this case, no change of the MI basis is required to eliminate bad denominators. The MIs are evaluated using the same implementation of the differential-equation method.

For the $\overline{\mathrm{MS}}$ renormalization, we require the renormalization constants $Z_{m_t}$, $Z_{m_H}$, and $Z_\lambda$ through three loops and $Z_{\alpha_s}$ through two loops, obtained from Refs.~\cite{Bednyakov:2012rb,Bednyakov:2012en,Bednyakov:2013eba}. Following Ref.~\cite{Kniehl:2015nwa}, we retain the imaginary parts of the MIs at all intermediate stages and take the real part only after obtaining the final expression for the top-quark propagator pole.

To validate our results, we verify the cancellation of the poles in $\varepsilon$, the independence of the results from the gluon gauge-fixing parameter, and the consistency of their renormalization-scale dependence with the known RG functions. In the gaugeless limit, the gauge-fixing parameter of the gluon is the only one that enters our calculation. We also reproduce the known two-loop results and independently evaluate the three-loop pure QCD contribution to the mass relation using the same IBP reduction and numerical methods. Finally, we confirm the three-loop result for the Fermi constant in the gaugeless limit obtained in Ref.~\cite{Martin:2025cas}, after accounting for the difference between the two renormalization prescriptions.

\prlsection{Results}
In our numerical analysis, we use the input parameters~\cite{ParticleDataGroup:2026mpi}
    $M_t = 172.56~\mathrm{GeV},$
     $M_H = 125.20~\mathrm{GeV},$
    $M_W = 80.369~\mathrm{GeV},$
    $M_Z = 91.1876~\mathrm{GeV},$
    $G_F = 1.1663787\times10^{-5}~\mathrm{GeV}^{-2},$
    $\alpha_s(M_Z) = 0.1177.$
We use $S_W^2=1-M_W^2/M_Z^2$.
The values of $M_t$ and $M_H$ are fixed at the stage of the numerical evaluation of the MIs. We introduce the expansion parameters
$
    a_s=\alpha_s(\mu)/4\pi,
    \qquad
    a_t=\alpha(\mu) M_t^2/4\pi M_W^2 S_W^2,
$
and the logarithm
$
    L=\ln \left(M_t^2/\mu^2\right).
$
Note that $a_t$ remains finite in the gaugeless limit.

For the relation between the $\overline{\mathrm{MS}}$ and pole masses of the top quark, we obtain
\begin{align}
    &\frac{m_t(\mu)}{M_t}-1
    =
    \delta_{\mathrm{QCD}}
    +\delta_1^{(m)}
    +\delta_2^{(m)}
        \nonumber\\
    \quad
    &+a_s^2 a_t\big(
    -1553.7
    +3754.5 L
    -496.72 L^2
    -180.50 L^3
    \big)
        \nonumber\\
    \quad
    &+a_s a_t^2\big(
    542.641
    -28.288 L
    -2209.8 L^2
    +1049.7 L^3
    \big)
    \nonumber\\
    \quad
    &+a_t^3\big(
    180.36
    -120.94 L
    +228.14 L^2
    -525.96 L^3
    \big),
    \label{eq:mt_result}
\end{align}
where $\delta_{\mathrm{QCD}}$ denotes the pure QCD contribution ~\cite{Tarrach:1980up,Gray:1990yh,Chetyrkin:1999ys,Chetyrkin:1999qi,Melnikov:2000qh,Marquard:2015qpa,Marquard:2016dcn}, while $\delta_1^{(m)}$ and $\delta_2^{(m)}$ denote the one- and two-loop~\cite{Kniehl:2015nwa} contributions involving electroweak interactions, respectively.

Combining Eq.~\eqref{eq:mt_result} with our three-loop result for $\Delta\bar{r}(\mu)$ according to Eq.~\eqref{eq:yukawa_mass}, we obtain
\begin{align}
    &\frac{m_{Y,t}(\mu)}{M_t}-1
    =
    \delta_{\mathrm{QCD}}
    +\delta_1^{(Y)}
    +\delta_2^{(Y)}
        \nonumber\\
    &\quad
    +a_s^2 a_t\bigg(
    -15.928
    +514.69 L
    -150.52 L^2
    -\frac{9}{4}L^3
    \bigg)
    \nonumber\\
    &\quad
    +a_s a_t^2\bigg(
    -48.18
    +11.588 L
    -21.063 L^2
    +\frac{729}{32}L^3
    \bigg)
        \nonumber\\
    &\quad
    +a_t^3\bigg(
    -1.8467
    -7.1522 L
    +0.4160 L^2
    -\frac{3645}{1024} L^3
    \bigg),
    \label{eq:my_result}
\end{align}
where $\delta_1^{(Y)}$~\cite{Hempfling:1994ar} and $\delta_2^{(Y)}$~\cite{Kniehl:2015nwa} are the corresponding lower-order contributions to the Yukawa mass. The pure QCD contribution is identical in
Eqs.~\eqref{eq:mt_result} and \eqref{eq:my_result}.
The results presented in Eqs.~\eqref{eq:mt_result}
and \eqref{eq:my_result} are provided as a Mathematica
notebook (\texttt{.nb}) in the Supplemental Material,
together with the result for $\Delta\bar{r}$ and
selected intermediate results of our calculation.

\begin{figure}[t]
    \centering
    \includegraphics[width=\linewidth]{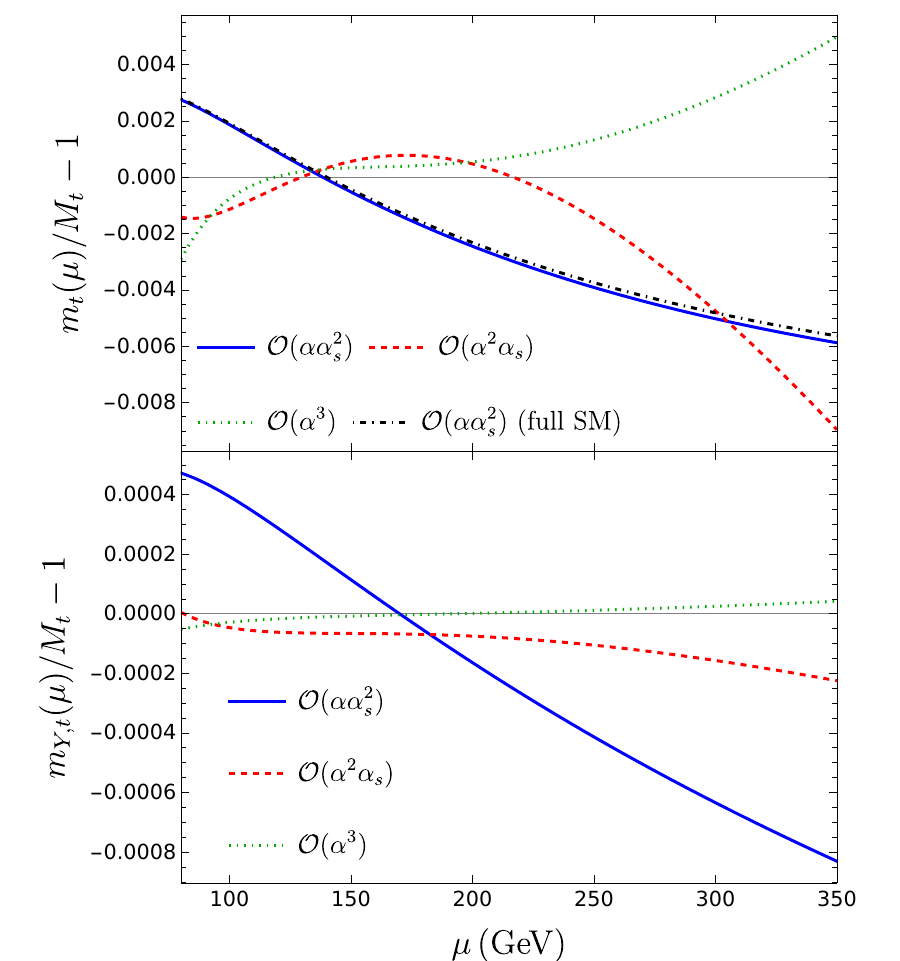}
    \caption{Individual three-loop contributions of orders
    $\mathcal{O}(\alpha\alpha_s^2)$,
    $\mathcal{O}(\alpha^2\alpha_s)$, and
    $\mathcal{O}(\alpha^3)$ to
    $m_t(\mu)/M_t-1$ (upper panel) and
    $m_{Y,t}(\mu)/M_t-1$ (lower panel)
    in the gaugeless limit of the SM as functions
    of the renormalization scale $\mu$. For comparison, the $\mathcal{O}(\alpha\alpha_s^2)$
contribution to $m_t(\mu)/M_t-1$ in the full SM
from Ref.~\cite{Gaggero:2026vmh} is also shown.}
    \label{fig:mass_corrections}
\end{figure}

Figure~\ref{fig:mass_corrections} shows the
$\mu$ dependence of the individual
three-loop contributions to $m_t(\mu)/M_t$
and $m_{Y,t}(\mu)/M_t$. The running $\overline{\mathrm{MS}}$ coupling constants
$\alpha(\mu)$ and $\alpha_s(\mu)$ are evaluated using
the \texttt{mr} package~\cite{Kniehl:2016enc}, yielding
$\alpha(M_t)=0.00784591$ and $\alpha_s(M_t)=0.107449$.

The three-loop corrections involving electroweak interactions are substantially smaller for the Yukawa mass than for the $\overline{\mathrm{MS}}$ mass. At $\mu=M_t$, the magnitudes of the contributions of orders $\mathcal{O}(\alpha\alpha_s^2)$, $\mathcal{O}(\alpha^2\alpha_s)$, and $\mathcal{O}(\alpha^3)$ are reduced by factors of approximately $10^2$, $10^1$, and $10^2$, respectively. This suppression is consistent with the cancellation of numerically large tadpole contributions between the mass relation and $\Delta\bar{r}(\mu)$ observed at lower orders~\cite{Kniehl:2014yia,Kniehl:2015nwa}. Its persistence at three loops provides an additional consistency check of our calculation.

Depending on the choice of $\mu$, the contributions of orders $\mathcal{O}(\alpha\alpha_s^2)$ and $\mathcal{O}(\alpha^2\alpha_s)$ can be comparable in magnitude. Retaining only the contribution with the highest power of $\alpha_s$ does not, therefore, necessarily provide a satisfactory approximation to the mixed QCD-electroweak corrections. The pure electroweak contribution to the Yukawa mass is generally smaller in the vicinity of $\mu=M_t$.

\begin{table*}[t]
    \centering
    \caption{Individual perturbative contributions to the
    differences $m_t(M_t)-M_t$ and $m_{Y,t}(M_t)-M_t$
    in the gaugeless limit of the SM, in units of MeV.}
    \label{tab:mass_shifts}
    \setlength{\tabcolsep}{4pt}
    \renewcommand{\arraystretch}{1.2}
    \begin{tabular}{l|rr|rrr|rrrr|r}
        \hline\hline
        Order
        & $\alpha_s$
        & $\alpha$
        & $\alpha_s^2$
        & $\alpha\alpha_s$
        & $\alpha^2$
        & $\alpha_s^3$
        & $\alpha\alpha_s^2$
        & $\alpha^2\alpha_s$
        & $\alpha^3$
        & $\alpha_s^4$ \\
        \hline
        $m_t(M_t)-M_t$
        & $-7869.21$
        & $12728.83$
        & $-1842.04$
        & $-409.74$
        & $-433.01$
        & $-555.11$
        & $-252.77$
        & $133.14$
        & $66.74$
        & $-205.8(4)$ \\
        $m_{Y,t}(M_t)-M_t$
        & $-7869.21$
        & $1676.35$
        & $-1842.04$
        & $-119.51$
        & $52.62$
        & $-555.11$
        & $-2.59$
        & $-11.82$
        & $-0.68$
        & $-205.8(4)$ \\
        \hline\hline
    \end{tabular}
\end{table*}

Table~\ref{tab:mass_shifts} lists the individual contributions
to $m_t(M_t)-M_t$ and $m_{Y,t}(M_t)-M_t$ through three loops,
as well as the four-loop pure QCD contribution~ \cite{Marquard:2015qpa,Marquard:2016dcn}.
For both mass definitions, the magnitude of the sum of the
contributions involving electroweak interactions decreases
with increasing loop order. At three loops, however, these
contributions exhibit different numerical patterns.
For the $\overline{\mathrm{MS}}$ mass, the positive
contributions of orders $\mathcal{O}(\alpha^2\alpha_s)$
and $\mathcal{O}(\alpha^3)$ compensate approximately $79\%$
of the negative $\mathcal{O}(\alpha\alpha_s^2)$ contribution,
yielding a total electroweak shift of approximately $-53$~MeV.
For the Yukawa mass, all three contributions have the same
sign, yielding a total shift of approximately $-15$~MeV.
The $\mathcal{O}(\alpha^2\alpha_s)$ contribution exceeds
the $\mathcal{O}(\alpha\alpha_s^2)$ contribution in magnitude
by a factor of about $4.6$.
Thus, including the corrections involving higher powers
of the electroweak coupling reduces the magnitude of the
three-loop electroweak shift in the $\overline{\mathrm{MS}}$
mass by a factor of about $4.8$, but increases that in the
Yukawa mass by a factor of about $5.8$.

For comparison, a recent study of top-quark pair production near threshold at FCC-ee~\cite{Defranchis:2025auz} projects an experimental precision of $6.8$~MeV for the top-quark mass in the potential-subtracted scheme, with a theoretical uncertainty of approximately $35$~MeV due to missing higher orders in nonrelativistic QCD. Although our corrections to the pole-to-$\overline{\mathrm{MS}}$ mass relation cannot be directly identified with shifts in the mass extracted from a threshold scan, their magnitude illustrates the importance of higher-order electroweak matching corrections at the level of precision envisaged for future colliders.

At order $\mathcal{O}(\alpha\alpha_s^2)$, we can compare our result with the recent calculation in the full SM~\cite{Gaggero:2026vmh}. At $\mu=M_t$, we obtain
\begin{equation}
    \left[
    \frac{m_t(M_t)}{M_t}-1
    \right]_{\mathcal{O}(\alpha\alpha_s^2)}
    \simeq
    \alpha\alpha_s^2
    \begin{cases}
        -16.171, & \text{gaugeless limit},\\
        -14.881, & \text{full SM}.
    \end{cases}
    \nonumber
\end{equation}
Despite the slightly different input masses used in the two calculations, the relative difference amounts to about $8.7\%$. A similar level of agreement is observed upon varying
the renormalization scale away from $\mu=M_t$,
as may be seen from Fig.~\ref{fig:mass_corrections}. The gaugeless limit thus captures the dominant part of this correction to the mass relation.

A comparable level of agreement was observed at one loop~\cite{Kniehl:2014yia} and attributed in part to the dominant contribution of the top-quark tadpole. At order $\mathcal{O}(\alpha^2)$, however, the gaugeless limit reproduces only about half of the full SM correction to the $\overline{\mathrm{MS}}$ mass~\cite{Kniehl:2015nwa}. The quality of this approximation therefore depends on the perturbative order under consideration.

\prlsection{Conclusions}
We calculated the three-loop electroweak and mixed QCD-electroweak threshold corrections to the top-quark mass and Yukawa coupling in the gaugeless limit of the SM. Our independent calculation of $\Delta\bar{r}$ confirms the result of Ref.~\cite{Martin:2025cas} after accounting for the difference in renormalization prescriptions.

At $\mu=M_t$, the individual three-loop electroweak and mixed corrections to the Yukawa matching coefficient are suppressed by one to two orders of magnitude compared with their counterparts for the mass relation. At $\mu=M_t$, retaining only the $\mathcal{O}(\alpha\alpha_s^2)$
contribution overestimates the magnitude of the total three-loop
electroweak correction to the $\overline{\mathrm{MS}}$ mass
by a factor of about $4.8$, while underestimating that to the
Yukawa mass by a factor of about $5.8$.

At order $\mathcal{O}(\alpha\alpha_s^2)$, our result for the mass relation differs from the full SM result by approximately $9\%$ at $\mu=M_t$. Our results demonstrate the numerical importance of the remaining three-loop electroweak contributions within the gaugeless limit and provide additional matching coefficients for precision studies of the SM, including analyses of electroweak vacuum stability.

\prlsection{Acknowledgments}
We would like to thank A.I.~Onishchenko and V.N.~Velizhanin for interesting and stimulating discussions. 
The work of M.A.B. and B.A.K. was supported by the German Research Foundation DFG through Grant No.~KN 365/16-1.
The work of O.L.V. was supported by the DFG Research Unit FOR 2926 through Grant No.\ KN 365/13-2.

\bibliographystyle{apsrev4-2}
\bibliography{litr}

\end{document}